# Exploring the Patent Landscape of Data Center Power Technologies Using LLMs

By

**Jaiwin Mehta and Prasad Enjeti**

Texas A&M Power Electronics / Power Quality Laboratory

**Abstract:** In this article, we look at why searching US patent databases is a daunting task for a university researcher, industry engineer, expert witness, investor or patent attorney, and how an AI tool can make it simple. Furthermore, in emerging areas such as data center power requirements/architectures, conference and journal publications seem to be a lagging indicator. The real frontier is in Patent filings by large scale data center developers [1]. There seems to be real speed mismatch, the AI data center buildout is moving faster than any published review cycle. By the time a paper clears months of peer review, the architecture it describes is already two generations old and patents file in weeks. Furthermore, a single patent family can cover several topologies / control strategies, and packaging approaches in multiple independent claims. A paper usually gets one contribution, and this does not seem to work in academia in favor. It is therefore imperative that an easy-to-use patent search tool can be a real asset to many researchers and industry engineers alike. Our LLM-assisted Patent Search Pipeline (PSP) meets this need. It connects live to the USPTO, finds the right CPC code from plain words, downloads an entire technology area and answers any question about it in plain English, citing every patent it uses. It also separates independent from dependent claims and maps the companies and inventors behind them, so engineers without legal training can read the patent frontier as it forms.

## 1. Introduction:

It is well known in emerging areas such as data center power requirements/architectures; conference and journal publications seem to be a lagging indicator. Peer review alone can take from many months to more than a year [2]. A US patent application, by contrast, is published by law about 18 months after it is first filed, whether it has been examined [3]. Large companies have also moved away from publishing research papers while still patenting what they build [1], so a hyperscaler's rack power shelf, busbar or battery backup design may appear in public only as a patent. Papers still matter: most patents build on earlier published science [4], and the two records are best read together.

In view of the above, here at Texas A&M Power Electronics & Power Quality Lab we have built a Patent Search Pipeline (PSP). Our PSP is an LLM powered AI-Agent, employs Application Program Interface (API) keys and connects to US patent office (USPTO) [5]. The API interface allows power electronics engineers / graduate students to search these databases to extract needed information, and to ask any question about a patent in plain English, which makes patents easy to understand for readers without a legal background.

Key features of our tool are:

- **Live USPTO record:** always the latest official data, granted patents and published applications.
- **CPC finder:** find the patent office's technology code by describing your topic in your own words.
- **Full pulls:** download every patent in a technology area, with full text.
- **Ask the library:** plain-English questions across every stored patent, with cited answers and memory.
- **Claims made clear:** independent and dependent claims separated, with their commercial meaning.
- **Complete patent record:** examination history, office actions, PTAB challenges, owners, funding and the official PDF.
- **Companies and inventors:** who files, how much is still pending, and who the inventors are.
- **Weekly alerts and access:** a Tuesday email of new grants, and use from any device with your own account.

## 2. LLM Assisted Patent Search Pipeline (PSP) Explained:

Fig. 1 shows the PSP from left to right: the open data of the US patent office, the collection and storage of that data, the analysis, and what the reader sees. The features added since our first version are outlined in orange. The steps below follow the same order, from the point of view of a power electronics engineer.

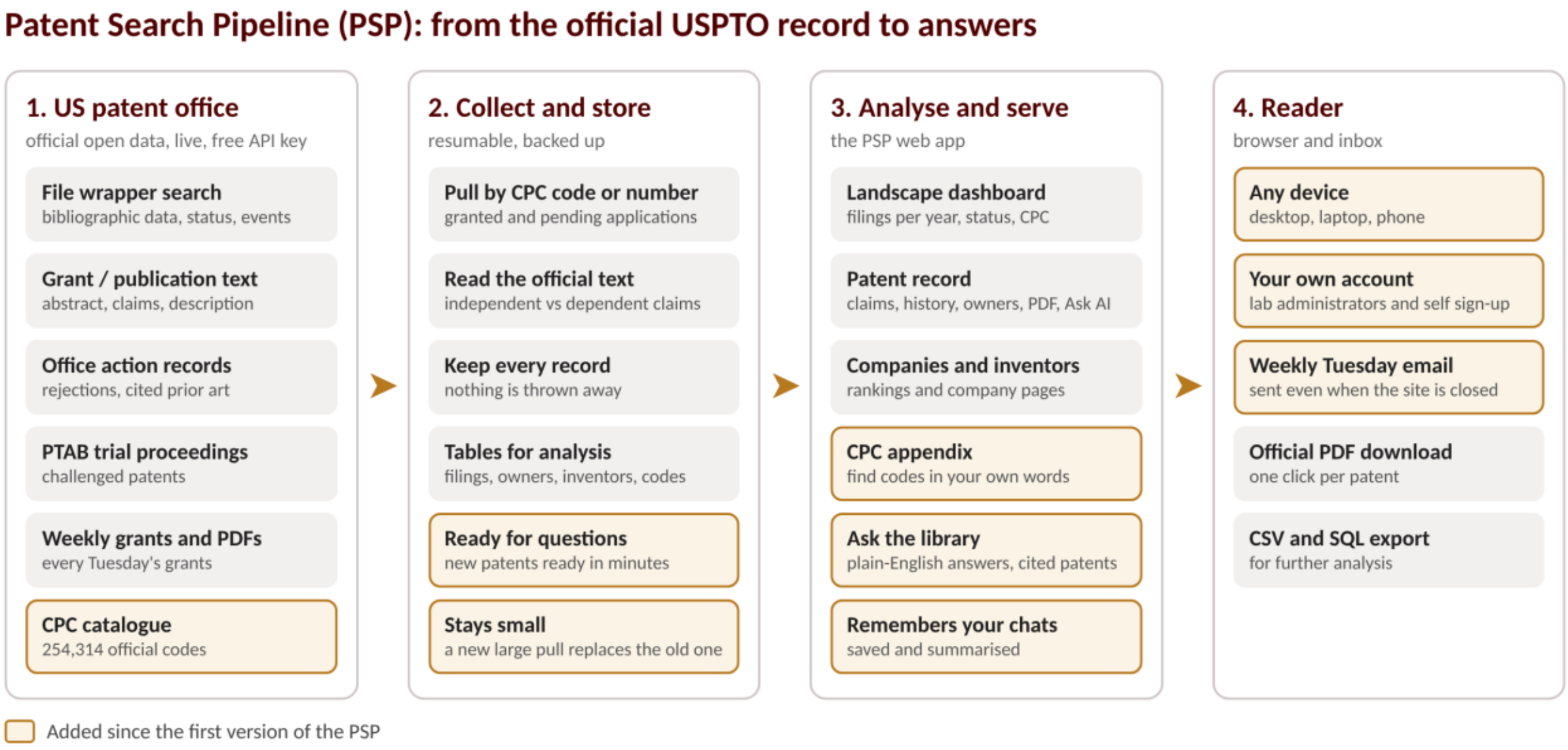

*Fig. 1. Architecture of the PSP: the official USPTO record is collected, stored in full, analysed and served to the reader. Orange boxes are new in this version.*

**Step-1: Get the keys (once, for the lab).** The USPTO Open Data Portal gives a free API key to anyone who registers a USPTO.gov account, which has been required since 18 June 2026 [6], [5]. An OpenAI key is needed only for the AI features. The keys stay on the server and never reach the reader's browser.

**Step-2: Open the PSP.** It runs on an ordinary laptop or a lab website. Lab administrators sign in with their own ids; anyone else can create an account to browse and search. The AI features are kept for the administrators because each question has a small cost. The pages adapt to a desktop, a laptop, or a phone.

**Step-3: Find the CPC code for your topic.** Every patent is filed under Cooperative Patent Classification (CPC) codes, the patent office's subject labels, much like a library shelf number [7]. Most engineers do not know the code for their topic, so the PSP now has a CPC appendix with all 254,314 official codes. The engineer types the topic as they would say it, for example “power systems for server racks”. The PSP returns the closest official codes by meaning, the codes whose titles contain those words, and the code tree for browsing. Specific words work best: “rack power systems” returned codes for mechanical racks and pinions.

**Step-4: Download everything under that code.** The Fetch page offers a search by technology (CPC code, status and years), a full pull of every granted patent and published application in an area, or a look-up by patent number. A full pull first shows how many filings it will bring in and can be paused and resumed. Each patent arrives with its abstract, claims, and description, and is ready for questions within minutes.

**Step-5: Ask questions in plain English.** Ask the library for answers from every stored patent at once and cite each patent it uses, so every answer can be checked. It also remembers earlier questions in a saved chat, so a follow-up such as “the newest one” is understood. Each patent page also has its own Ask AI tab that answers that one patent.

**Step-6: Read the patent and size up the field.** Each patent opens one page with its dates, owner, claims and examination history, and the official PDF is one click away. The Organizations page shows who files the most, and each company page lists its technology areas and inventors.

**Step-7: Stay current.** The USPTO grants patent every Tuesday [8]. The PSP emails the new grants in a chosen list of CPC codes each Tuesday, even when nobody has the site open.

## 3. Example # 1: Who Patents Power Systems for Server Racks?

This example starts from a question a power electronics engineer might ask: which companies patent power systems inside server racks, and what exactly do they protect? We used the steps of Section 2 as follows.

**Finding the code.** In the CPC appendix, we described the topic as “power systems for server racks”. Fig. 2 shows the result: G06F 1/26 (power supply means) came first, followed by G06F 1/263 (switching between several supplies such as battery and AC), and the server rack code H05K 7/1485 appeared further down. Rack hardware is mostly classified under H05K, so our collection holds every 2026 US filing in H05K: 6,817 filings from 1,783 owners, downloaded in one full pull.

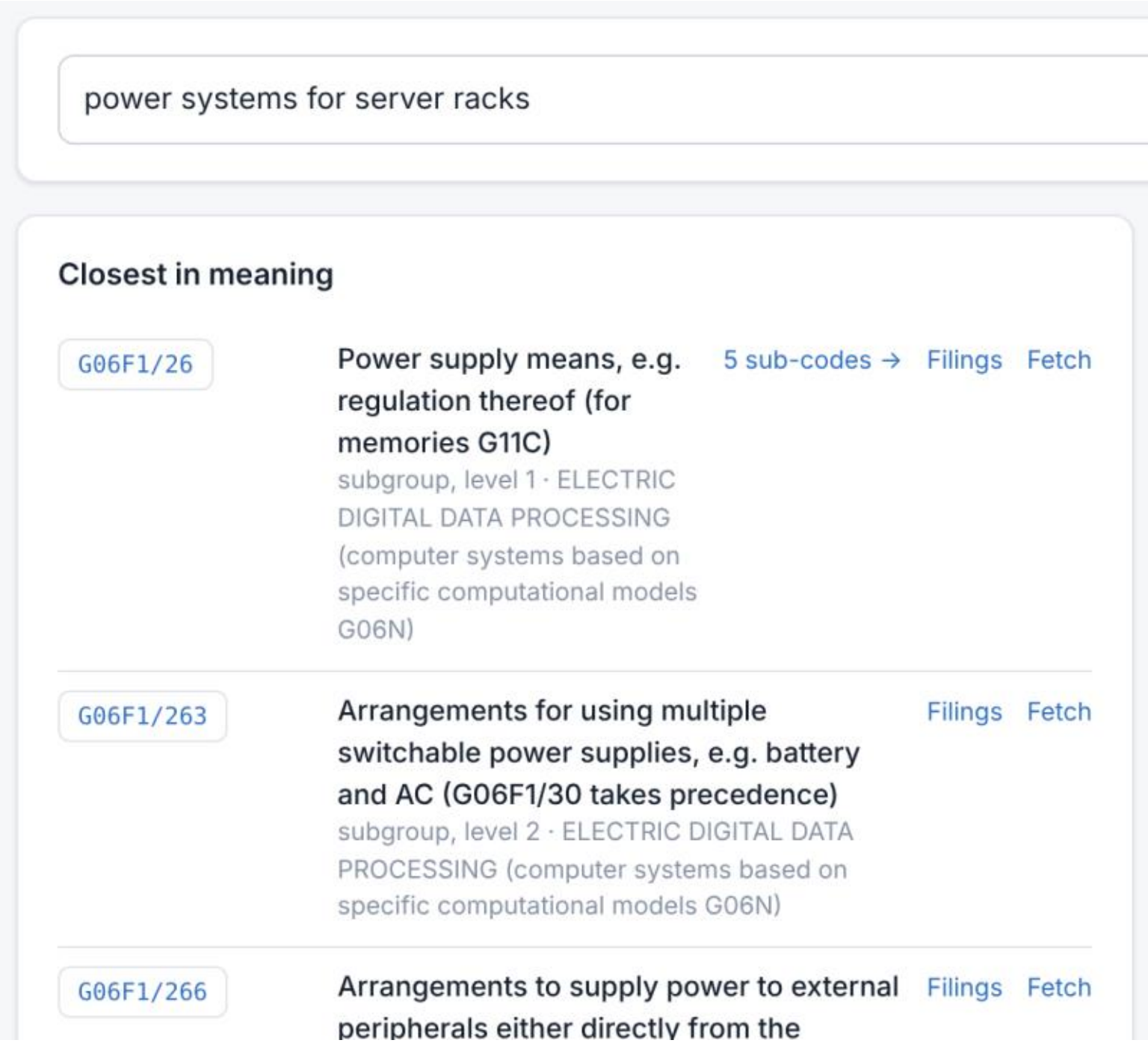

*Fig. 2. Example 1: the CPC appendix finds the official codes for “power systems for server racks”.*

**Asking the library.** We then asked: “Which companies patent power systems for server racks, such as rack power input modules, power shelves and battery backup units? Give a short note on each filing.” The answer (Fig. 3) went company by company with a one-line note on each filing and listed every patent it cited as a card that opens the full record. Table I lists the filings it named for the first eleven companies.

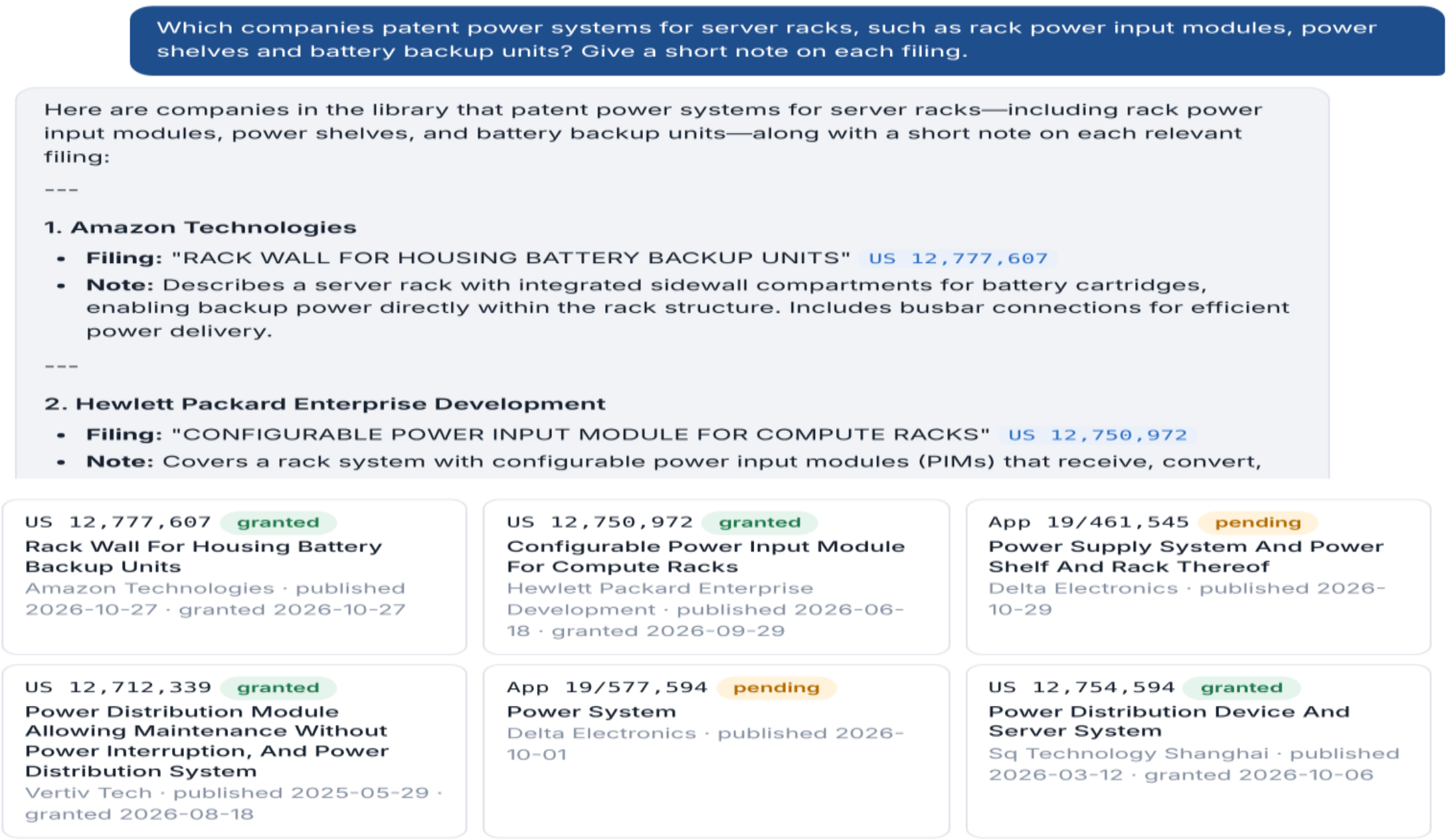

*Fig. 3. Example 1: Ask the library to answer the question of company by company (top) and shows the patents it cited (bottom).*

*Table I. Rack power filings named in the answer of Fig. 3 (first eleven companies, in the order given).*

| Company | Filing | Title | Status |
| --- | --- | --- | --- |
| Amazon Technologies | US 12,777,607 | Rack Wall for Housing Battery Backup Units | Granted |
| Hewlett Packard Enterprise | US 12,750,972 | Configurable Power Input Module for Compute Racks | Granted |
| Delta Electronics | App 19/461,545 | Power Supply System and Power Shelf and Rack Thereof | Pending |
| Delta Electronics | App 19/577,594 | Power System | Pending |
| Vertiv Tech | US 12,712,339 | Power Distribution Module Allowing Maintenance Without Power Interruption | Granted |
| Sq Technology Shanghai | US 12,754,594 | Power Distribution Device and Server System | Granted |
| Digital Porpoise | US 12,712,340 | Modular Power Box | Granted |
| Legrand AV | US 12,683,365 | Modular Power Distribution System | Granted |
| Dell Products | US 12,772,409 | Server Information Handling System Power Supply Unit Installation System | Granted |
| Schneider Electric | US 12,689,188 | Expandable Power Distribution Unit for Uninterruptible Power Supply | Granted |
| Power Concepts NZ | US 12,588,157 | Modular Power System | Granted |

As Table I shows, a single question surfaced rack power input modules, power shelves, battery backup and power distribution units, from both computer makers (Amazon, HPE, Dell) and power equipment makers (Delta, Vertiv, Schneider Electric, Legrand). Three of the filings are still pending applications, which shows what is not yet protected.

**Following up.** In the same chat we asked: “Tell me more about the HPE one: what are its independent claims, in plain English?” Because the chat remembers the earlier answer, it identified US 12,750,972 without being told about the number and explained its three independent claims (Fig. 4).

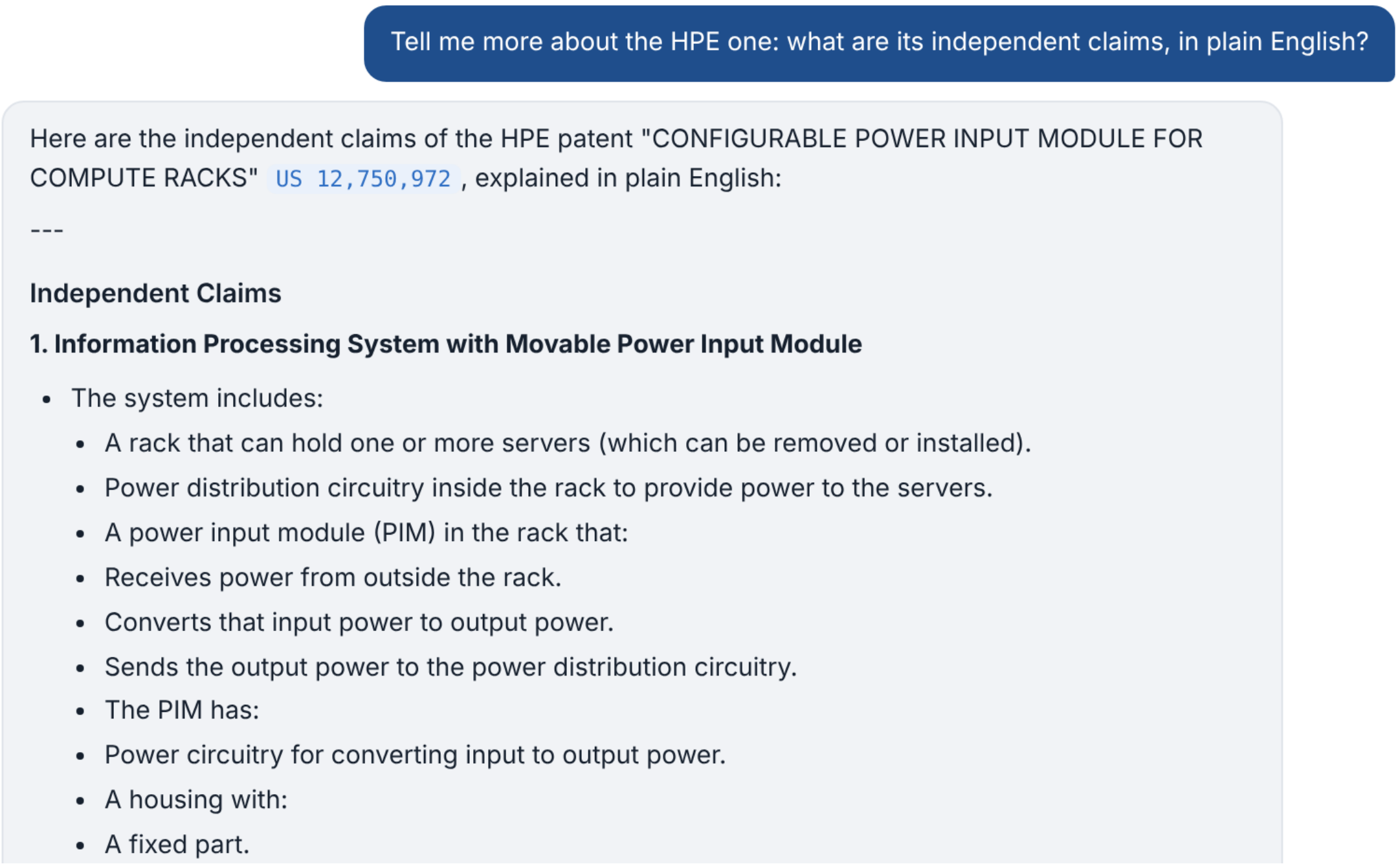

*Fig. 4. Example 1: a follow-up question in the same chat; the PSP knows which patent “the HPE one” is.*

**Reading the claims.** Fig. 5 shows the claims of US 12,750,972, “Configurable Power Input Module for Compute Racks”, with the filter set to independent claims. It was filed on 16 December 2024, published on 18 June 2026 and granted on 29 September 2026, with 20 claims of which 3 are independent. Claim 1 covers a rack whose power input module takes power from outside the rack, converts it and feeds the rack's power distribution, with input and output assemblies that move relative to a fixed part of the housing. Claim 12 claims the same with a pair of modules and claim 20 claims the module on its own. Claims 2 to 11 add details to claim 1 and claim 13 to 19 to claim 12.

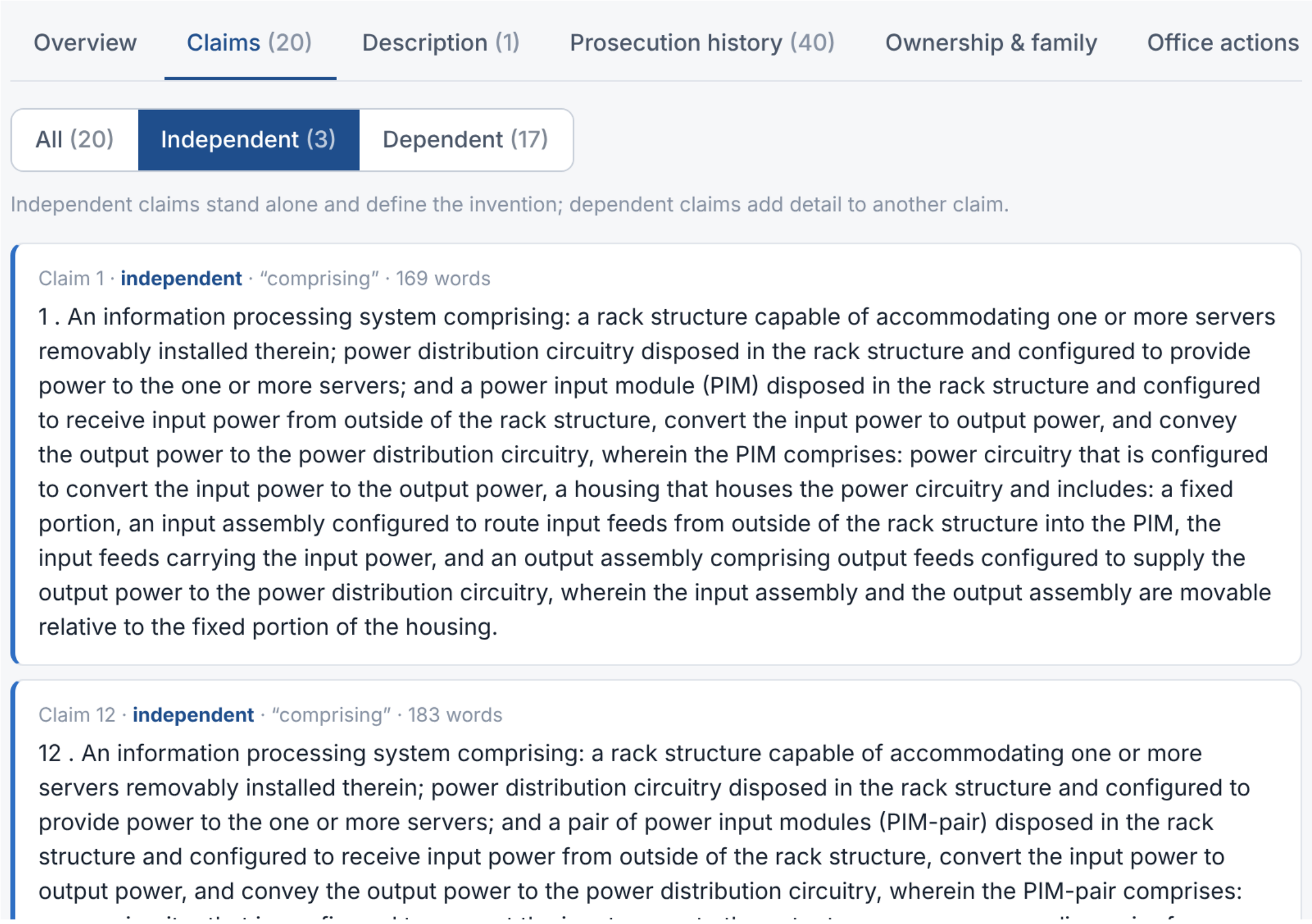

*Fig. 5. Example 1: the independent claims of US 12,750,972 (HPE), claims 1 and 12 shown.*

For a product team, this reading is the starting point, not the verdict. The independent claims are the outer boundary of what HPE can stop others from doing, and the movable input and output assemblies are the features a designer would study first when comparing a rack power design against them. The final opinion belongs to a patent attorney.

## 4. Example # 2: Who Files in Electronics Enclosures and Cooling?

The second example uses the same 2026 H05K collection to answer a business question: which companies file the most, and who are their inventors? Fig. 6 shows the Organizations page filtered to H05K. Samsung Electronics leads with 358 filings, followed by Samsung Display (208), Dell (138), Murata (137), Huawei (118), and Intel (100). The bar beside each name shows how much of the portfolio is granted and how much is still pending.

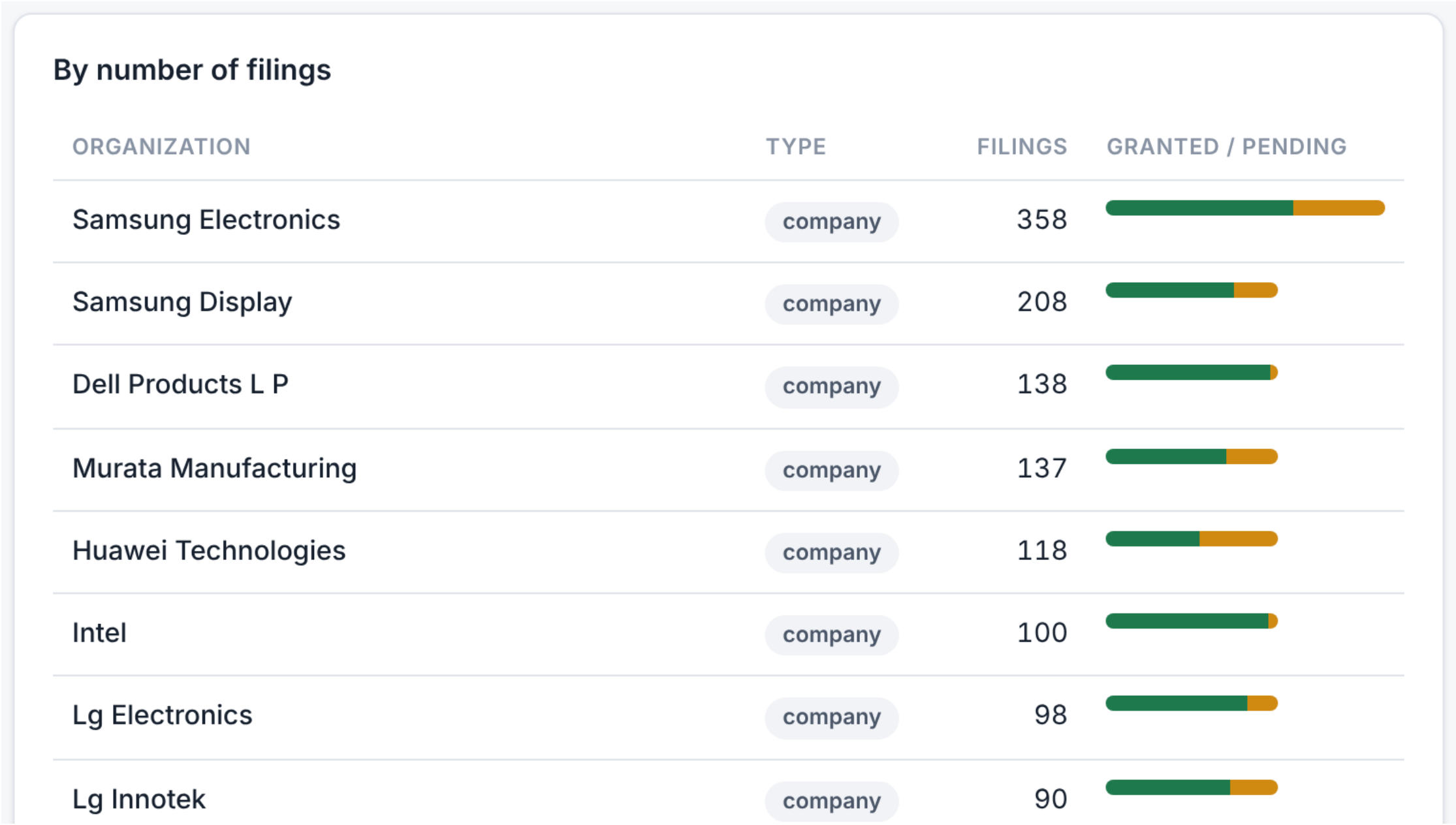

**By number of filings**

| ORGANIZATION | TYPE | FILINGS | GRANTED / PENDING |
| --- | --- | --- | --- |
| Samsung Electronics | company | 358 | |
| Samsung Display | company | 208 | |
| Dell Products L P | company | 138 | |
| Murata Manufacturing | company | 137 | |
| Huawei Technologies | company | 118 | |
| Intel | company | 100 | |
| Lg Electronics | company | 98 | |
| Lg Innotek | company | 90 | |

*Fig. 6. Example 2: owners of 2026 US filings in CPC H05K, with granted (green) and pending (orange) shares.*

Dell is the leading data center hardware company in this list, so we opened its company page (Fig. 7). Dell has 138 filings in the collection, 131 granted and 7 pending. All 138 are in H05K and 58 also in G06F (computing). Its most active inventors are Sandor Farkas of Round Rock, Texas (11 filings), Qinghong He of Austin (7), and Padmanabhan Narayanan of Chennai, Eduardo Escamilla of Round Rock and Bhyrav Mutnury of Austin (6 each). For a research group this shows whose work to follow and whom to approach.

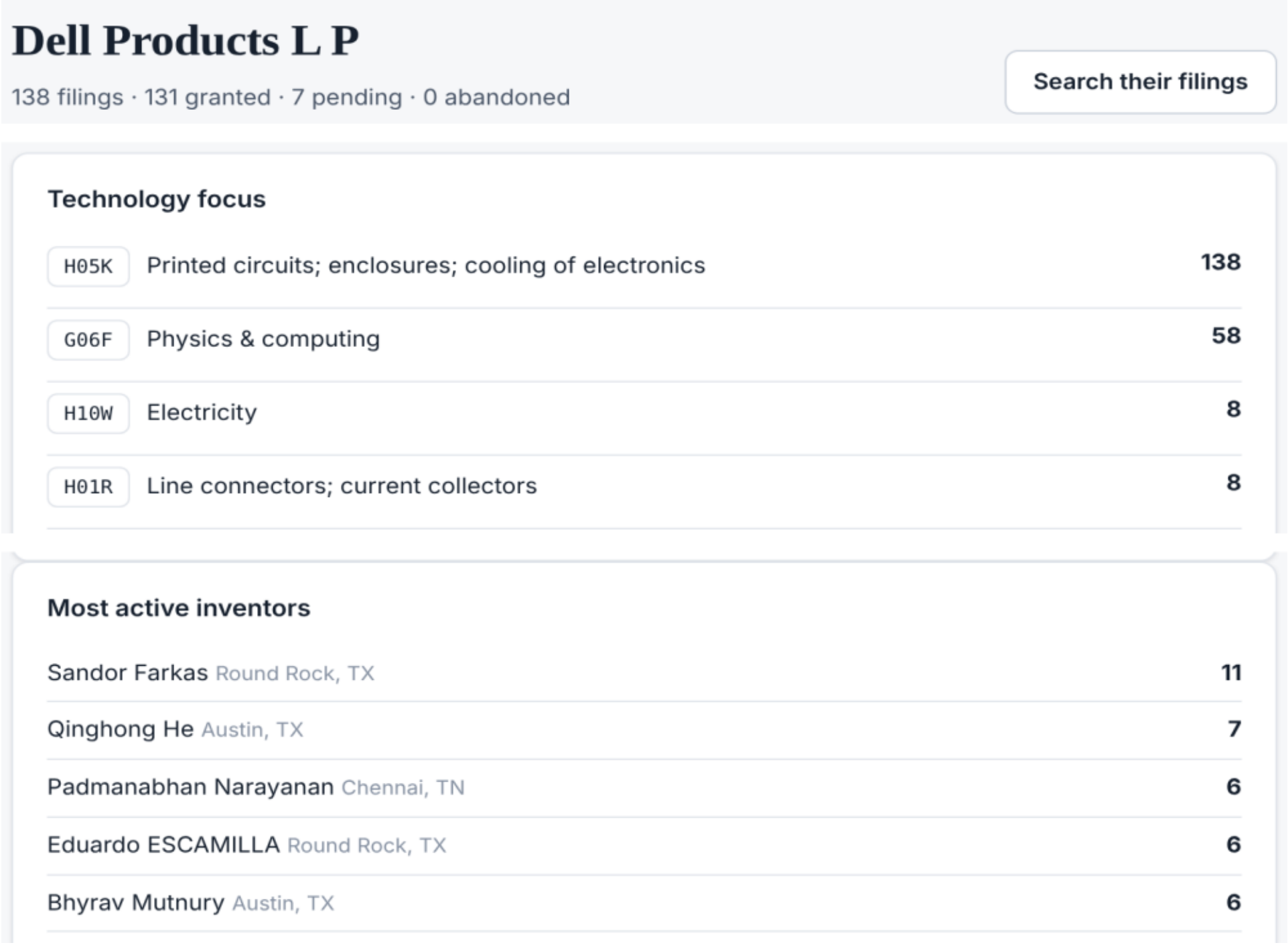

**Dell Products L P**

138 filings · 131 granted · 7 pending · 0 abandoned

Search their filings

**Technology focus**

| | | |
| --- | --- | --- |
| H05K | Printed circuits; enclosures; cooling of electronics | 138 |
| G06F | Physics & computing | 58 |
| H10W | Electricity | 8 |
| H01R | Line connectors; current collectors | 8 |

**Most active inventors**

| | | |
| --- | --- | --- |
| Sandor Farkas | Round Rock, TX | 11 |
| Qinghong He | Austin, TX | 7 |
| Padmanabhan Narayanan | Chennai, TN | 6 |
| Eduardo ESCAMILLA | Round Rock, TX | 6 |
| Bhyrav Mutnury | Austin, TX | 6 |

*Fig. 7. Example 2: the Dell company page, with its filing counts, technology focus and most active inventors.*

# 5. Key Features of the Proposed PSP

This section defines each key feature listed in Section 1.

**Live USPTO records.** The PSP connects live to the USPTO Open Data Portal through an API key [5], with no static or purchased dataset. It covers granted patents and published pending applications side by side, including abandoned ones and their examination status.

**CPC finder.** The CPC appendix holds all 254,314 official CPC codes [7]. It finds codes by meaning as well as by keyword, so an engineer can describe a topic in plain words, and every code links to the filings already stored and to a download of that code.

**Full pulls.** A full pull collects every granted patent and published application in a technology area. It shows the expected size first, can be paused and resumed, and later runs downloads only what has changed. On the lab's free website, a new large pull replaces the previous one to keep storage small.

**Ask the library.** Questions in plain English are answered from all stored patents at once, from their abstracts, description summaries and independent claims. Every answer cites the patents it used; counts are exact when the question asks “how many”, and each user's chats are saved, with long chats summarized so that the context is kept.

**Claims made clear.** The PSP separates independent from dependent claims and shows which claim each dependent claim builds on. The independent claims set the boundary of the protection; the dependent claims are the owner's fallback positions.

**Complete patent records.** From the official USPTO XML, the PSP shows the abstract, all claims, the description, cited patents, and the complete examination history. Office actions come with the examiner's letter, the rejection types and the prior art cited. Patents challenged by the Patent Trial and Appeal Board are flagged. Recorded assignments show who owns each patent today, the federal funding statement shows which inventions came from public money, and the official PDF downloads with one click.

**Companies and inventors.** The Organizations page ranks owners by filings with their granted and pending shares, and each company has a profile with its technology areas and most active inventors. An “approachable” ranking weighs recent activity (45%), growth (35%) and smaller portfolio size (20%) to point to fast-moving smaller players.

**Weekly alerts and access.** Every Tuesday the PSP emails the week's new grants in a chosen list of CPC codes, with owners, abstracts, PDF links, and a spreadsheet [8]. The email is sent automatically even when the lab's laptop and the website are closed. The site works on any device, and each user has an account.

# 6. Related Work

**Why patents can lead papers.** Peer-reviewed publication is slow. Björk and Solomon measured the time from submission to publication across scholarly journals and found delays that run from many months to well over a year, depending on the field [2]. A patent application fixes its priority date on the day it is filed, and US law then publishes it on a known schedule, normally 18 months after the earliest filing date [3]. Johnson and Popp studied how that rule changed the timing of disclosure [9].

**Patents and papers are linked, but they are not the same record.** Ahmadpoor and Jones traced citation paths between US patents and scientific papers and showed that most patents connect to prior science, and most cited papers connect to later patents [4]. Marx and Fuegi built an open dataset of patent citations to scientific articles [10]. In data center power specifically, Krein reviewed the power delivery challenges and the power electronics that address them [11]. We found no peer-reviewed study that compares patent and paper volumes for data center power.

**Patent analysis methods.** Abbas et al. reviewed patent analysis tools and grouped them into text-mining and visualization approaches [12]. Krestel et al. surveyed deep learning for patent tasks such as classification, retrieval and generation [13], and Jiang and Goetz updated that picture for large language models [14]. Representative methods include CPC classification with a fine-tuned BERT model [15], prior-art search by full-text similarity [16], keyword-based element extraction for Chinese patent retrieval [17], and search-depth allocation for prior-art retrieval with compact embeddings [18]. These works improve how patents are found or classified. They do not give an engineer a working tool, and several depend on fixed research corpora.

**Open patent data.** The Harvard USPTO Patent Dataset provides millions of US applications, including rejected ones, for machine learning research [19]. BIGPATENT provides US patents with human-written abstracts for summarization research [20]. The Lens links patents to scholarly works at a global scale [21]. These are snapshots or large platforms. None is a small open tool that a single laboratory can run against the live USPTO record.

**Where does this work sit?** The PSP is an engineering contribution, not a new retrieval algorithm. It combines four things that the works above treat separately: live access to the official record, pending applications with their examination history, a field-specific landscape built on CPC codes, and a language-model assistant that answers only from the stored record. It has not been benchmarked against the retrieval methods in [15]–[18].

# 7. Results

## 7.1 What the PSP did in the examples

- **Finding the code:** a plain-words description, “power systems for server racks”, returned the official power supply code G06F 1/26 first and the server rack code H05K 7/1485 among the closest codes (Fig. 2).
- **Downloading a field:** one full pull stored all 6,817 public 2026 US filings in H05K (5,176 granted, 1,641 pending) from 1,783 owners, with full text.
- **Answering a question:** one question named eleven companies and their rack power filings, each one cited and clickable (Fig. 3, Table I); one follow-up explained all three independent claims of US 12,750,972 (Fig. 4).
- **Sizing up companies:** Dell, the leading data center hardware filer in H05K, has 138 filings, 131 granted, and its five most active inventors account for 36 of them (Fig. 7).

## 7.2 What the patent record shows about data center power

These counts were returned by the USPTO Open Data Portal on 15 November 2026 through the PSP and cover US utility filings that were public on that date. There is no single CPC code for data center power, so we used H05K 7/1492 (server racks with power distribution) as the core measure and compared it with data-center cooling (H05K 7/20709 to 7/20836) and the broad power-electronics subclasses H02M and H02J [7].

**Finding 1: rack power filings nearly doubled.** Fig. 8 shows that rack power distribution filings fell from 139 in 2017 to 69 in 2022, then rose to 130 in 2024, up 88% in two years. Data-center cooling grew from 439 filings in 2016 to 861 in 2024.

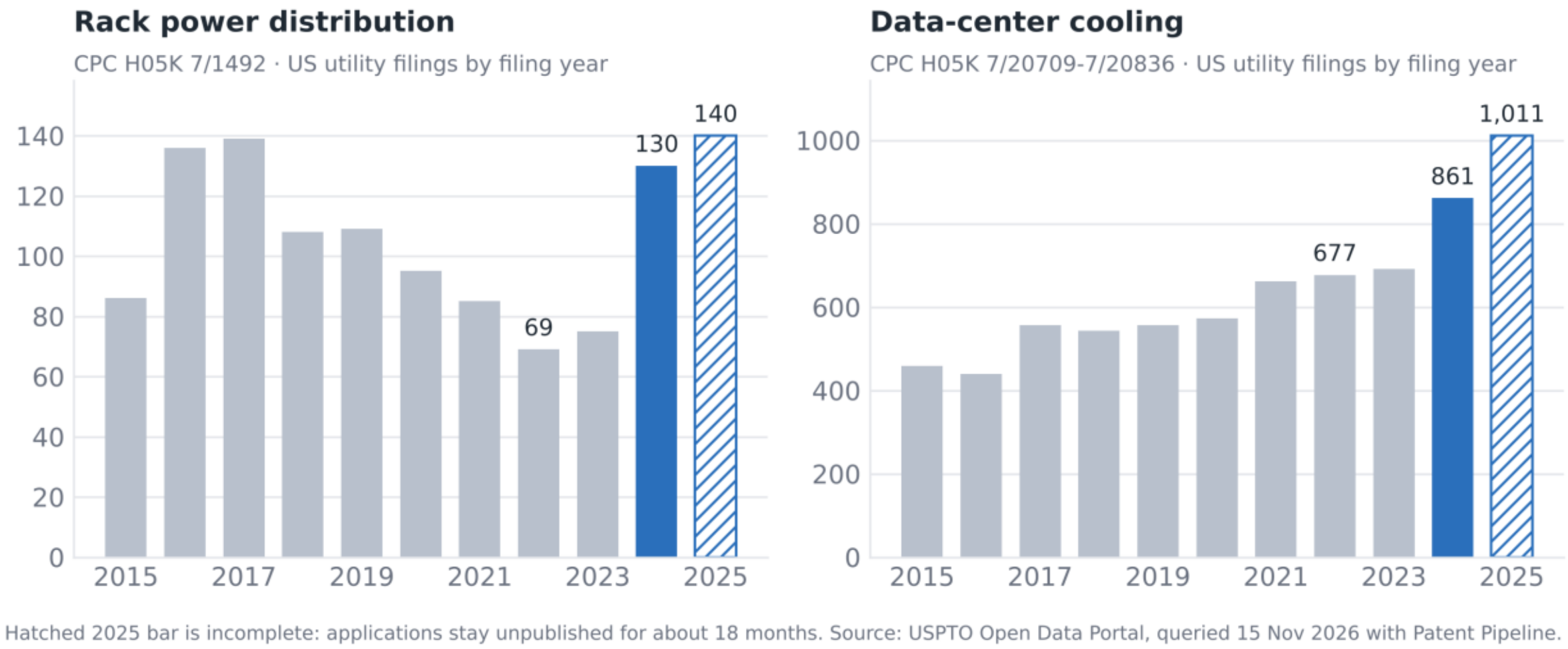

*Fig. 8. US utility filings by filing year for rack power distribution (CPC H05K 7/1492) and data-center cooling (CPC H05K 7/20709 to 7/20836). The 2025 bars are incomplete.*

**Finding 2: the growth is specific to data centers.** Table II shows that power electronics as a whole did not grow the same way: H02M filings were 3,907 in 2022 and 3,871 in 2024. Filings with “data center” or “server rack” in the title also stayed flat, so title words alone miss the trend that the CPC code reveals.

*Table II. US utility filings by filing year for the comparison groups (2025 is incomplete).*

| Group | 2015 | 2019 | 2022 | 2023 | 2024 | 2025 |
| --- | --- | --- | --- | --- | --- | --- |
| Data-center racks and rooms (H05K 7/1485–7/1498) | 349 | 411 | 329 | 368 | 434 | 375 |
| Computing power supply and backup (H05K 7/1492, H02J 9/06, G06F 1/26, G06F 1/30) | 1,567 | 1,508 | 1,351 | 1,272 | 1,180 | 1,100 |
| “Data center” or “server rack” in title, any CPC | 275 | 250 | 282 | 289 | 284 | 223 |
| Same title terms and a power CPC | 25 | 38 | 30 | 34 | 37 | 30 |
| Power conversion, all (H02M) | 3,215 | 3,867 | 3,907 | 4,057 | 3,871 | 3,298 |

| Group | 2015 | 2019 | 2022 | 2023 | 2024 | 2025 |
| --- | --- | --- | --- | --- | --- | --- |
| Power supply and distribution, all (H02J) | 5,384 | 6,235 | 6,997 | 7,175 | 6,802 | 5,754 |

**Finding 3: equipment makers lead rack power.** Fig. 9 shows the first-named applicants among the 529 rack power distribution filings from 2021 to 2026: Dell (59), Vertiv (26), Intel (25), Microsoft (22) and Nvidia (20), together 29% of the class.

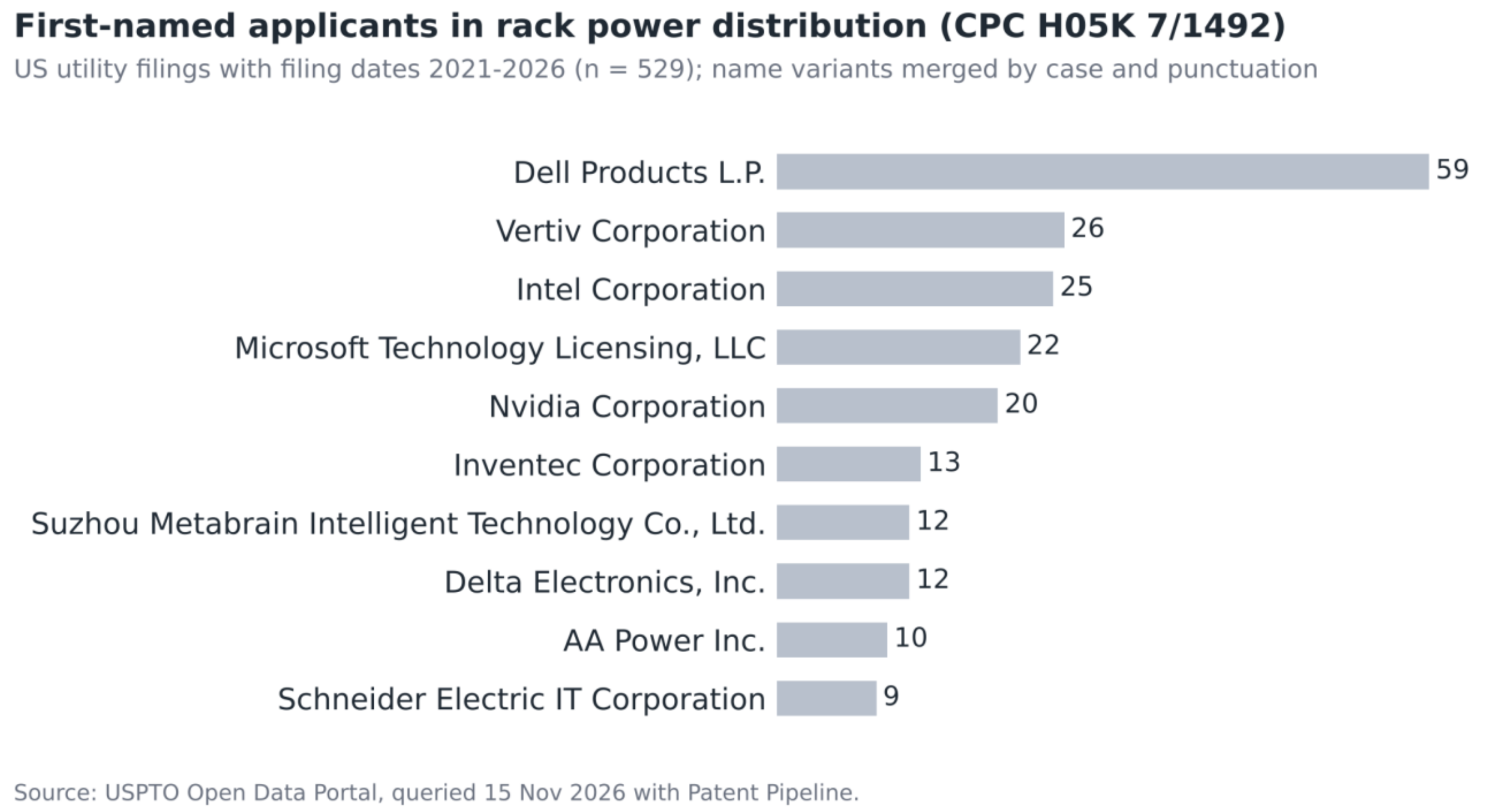

*Fig. 9. First-named applicants in rack power distribution (CPC H05K 7/1492), US utility filings with filing dates 2021–2026, n = 529.*

## 8. Limitations

- **Recent filings are always under-counted.** Applications stay confidential for about 18 months after filing, and some stay unpublished until grant [3], [9]. The latest one to two years in Fig. 8 and Table II are lower bounds.
- **Answers come only from what was downloaded.** Ask the library sees only the stored collection, and a broad question may miss a filing or name a loosely related one, which is why every answer cites its patents for checking.
- **Plain words can mislead the CPC finder.** An ambiguous word such as “rack” can return unrelated codes, so the specific wording matters.
- **The company ranking is a heuristic.** The “approachable” weights were chosen by us and have not been tested against outcomes, and subsidiaries or spelling variants can appear as separate owners.

- **Scope and legal detail.** The PSP covers US filings only, counts filings rather than inventions, and its plain-English explanations simplify legal detail; they are not a substitute for a patent attorney.

## 9. Conclusion

This article presented the PSP, a tool that takes a power electronics engineer from a question in plain words to the right CPC code, the full set of patents, a cited answer and the claims that matter, with no legal training needed. In the examples, one question about rack power systems named eleven companies and their filings, and one follow-up explained the independent claims of HPE's power input module patent. The patent record itself shows that data center power is moving fast. Rack power filings rose 88% from 2022 to 2024 while power electronics stayed flat, and equipment makers such as Dell, Vertiv, Intel, Microsoft and Nvidia lead. Because applications are published about 18 months after filing, the real recent numbers are higher. The next step is a matched count of research papers on the same topics, to measure how much of this work never reaches a journal.